\documentclass[aps,prl,reprint,floatfix,superscriptaddress,amsmath,amssymb,nofootinbib]{revtex4-2}
\usepackage{graphicx,xcolor,booktabs,capt-of}
\usepackage[T1]{fontenc}
\usepackage[utf8]{inputenc}
\usepackage{txfonts}
\newcommand{\balanceLast}{}
\definecolor{citeink}{RGB}{17,65,107}
\usepackage[colorlinks=true,allcolors=citeink]{hyperref}
\newcommand{\F}{\mathcal F}
\hypersetup{pdftitle={A Global Spin Threshold for the Collisional Penrose Process in Kerr Spacetime},pdfauthor={Hao-Kang Chen, Pan-Pan Wang, Cheng-Gang Shao}}
\newcommand{\displaySpacing}{%
  \setlength{\abovedisplayskip}{5.6pt plus 1.3pt minus 1.3pt}%
  \setlength{\belowdisplayskip}{5.6pt plus 1.3pt minus 1.3pt}%
  \setlength{\abovedisplayshortskip}{2.4pt plus 1pt}%
  \setlength{\belowdisplayshortskip}{4pt plus 1.2pt minus 1pt}%
  \setlength{\jot}{3pt}}
\begin{document}
\title{A Global Spin Threshold for the Collisional Penrose Process in Kerr Spacetime}

\author{Hao-Kang Chen}
\affiliation{College of Physics, Chongqing University, Chongqing 401331, P. R. China}
\affiliation{National Gravitation Laboratory, MOE Key Laboratory of Fundamental Physical Quantities Measurement, School of Physics, Huazhong University of Science and Technology, Wuhan 430074, P. R. China}
\author{Pan-Pan Wang}
\email{ppwang@cqu.edu.cn}
\affiliation{College of Physics, Chongqing University, Chongqing 401331, P. R. China}
\author{Cheng-Gang Shao}
\affiliation{National Gravitation Laboratory, MOE Key Laboratory of Fundamental Physical Quantities Measurement, School of Physics, Huazhong University of Science and Technology, Wuhan 430074, P. R. China}
\affiliation{School of Physics and Optoelectronic Engineering, Yangtze University, Jingzhou 434023, P. R. China}
\begin{abstract}

Every rotating Kerr black hole admits particles with negative Killing energy in its ergoregion. We prove that neutral particles supplied from infinity can return more energy than they bring in if and only if the dimensionless spin exceeds $1/\sqrt{2}$. No finite sequence of collisions anywhere in a fixed subextremal Kerr exterior can lower this threshold, provided each collision conserves four-momentum and the particles follow geodesics between collisions. At or below threshold, the hole gains energy overall whenever it captures a negative-energy particle. Above threshold, one elastic collision of two equal-mass particles suffices for extraction.

\end{abstract}
\maketitle

\textit{Introduction.---}In the ergoregion of a rotating black hole, a particle can have negative Killing energy, the conserved energy associated with time translation at infinity \cite{kerr,pen,christ,pf}. In a Penrose decay, capture of a negative-energy fragment lets its partner carry away more energy than the parent supplied. If both fall in, the hole gains the full incident energy. Even an outgoing fragment can collide again, so net extraction depends on the entire sequence.

The high relative speeds required for extraction by decay \cite{bpt,wald,kov} motivated the study of collisional Penrose processes \cite{psk,ps,review}. Near extremality, the center-of-mass energy can diverge \cite{bsw,berti09,jac,isco} even when little energy escapes \cite{bej,har12,z12,mcw}. An outgoing target can enhance the gain \cite{schnitt,bert}, but preparing it in an earlier collision costs energy \cite{lp15,z15}. An efficiency bound for one reaction \cite{lp,oga,har16,z16} need not apply to the full sequence.

For equatorial decays at a radial turning point, Zhang and Prakapenia \cite{zhang2024turn} found a spin threshold of $1/\sqrt{2}$, where the prograde equatorial photon orbit meets the equatorial stationary limit. A collision can populate outgoing orbits inaccessible directly from infinity. Further collisions can redistribute energy and angular momentum before capture or escape. Previous work examined the cost of preparing such states in specific sequences \cite{schnitt,bert,lp15,z15}. Can an arbitrary sequence lower the turning-point threshold once all inputs are counted?

We prove that no finite sequence can lower the threshold, even with preparation arbitrarily far from the hole. At or below threshold, capturing even one negative-energy particle forces the hole to gain energy overall. Two candidate sets of particles with identical total energy and angular momentum can differ in whether they are realizable as the complete set of captures. Both results follow from a nonnegative quantity whose sum is conserved at collisions and which cannot increase along geodesics in this spin range. Above threshold, one elastic collision of two equal-mass particles suffices for extraction. At any subextremal spin, if all collisions occur at $r\le R$ and $R$ lies at or inside the prograde equatorial photon orbit, one equatorial collision at $R$ can approach the optimal recovery ratio for that region.

\textit{Global threshold.---}Consider a fixed Kerr exterior with spin $a=J_{\rm BH}/M^2$ in $(0,1)$, $G=c=M=1$ and signature $(-,+,+,+)$. Any finite number of neutral test particles can collide anywhere outside the horizon $r=h=1+\sqrt{1-a^2}$ in Boyer--Lindquist coordinates. Each collision conserves four-momentum. Otherwise particles follow future-directed timelike or null geodesics. All inputs come from infinity in the same exterior. This excludes particles from a past horizon or a preexisting bound population \cite{wilk,sch}. We exclude cycles that update the black hole parameters \cite{ruff,irr}.

Write $e=-p_t$ and $L=p_\phi$ for Killing energy and axial angular momentum. Count each participating input once, including rest energy. Denote the signed sums of incident, escaping and captured energies by $E_{\rm in},E_{\rm esc},E_H$, respectively. For finite networks we find
\begin{equation}
 \sup_{\rm networks}\eta>1\quad\Longleftrightarrow\quad
 a>a_c=\frac{1}{\sqrt{2}},\qquad \eta=\frac{E_{\rm esc}}{E_{\rm in}}.
 \label{main}
\end{equation}
The supremum runs over all such finite networks. The same threshold governs the existence of a network with $E_H<0$. The two tests can differ for a given network because $E_{\rm esc}-E_{\rm in}=-E_H-E_{\rm rem}$, where $E_{\rm rem}$ is the signed energy of products that neither escape nor enter the hole. We bound $E_H$ separately.

\begin{figure*}[t]
\centering
\includegraphics[width=\textwidth]{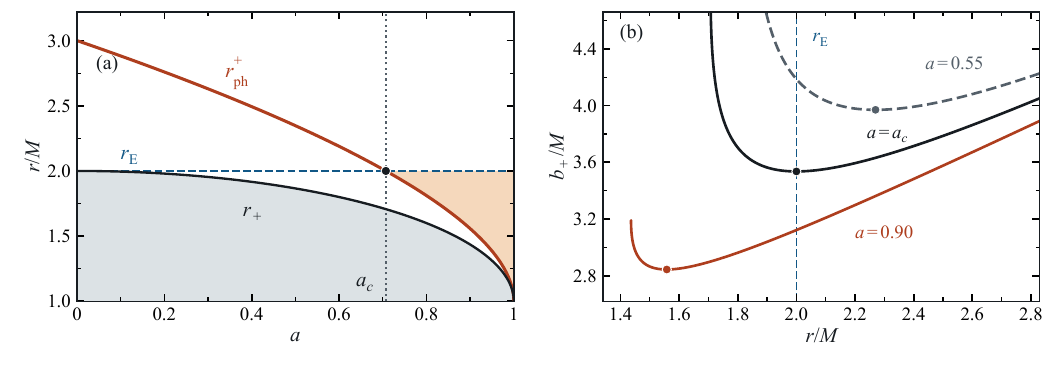}
\caption{(a) The prograde equatorial photon orbit $p=r_{\rm ph}^{+}$ meets the equatorial stationary limit $r_{\rm E}=2M$ at $a_c$. The shaded wedge admits extraction by elastic scattering. Gray marks the interior of the horizon $r_+=hM$. (b) The impact parameter $b_+(r)=L/e$ of a prograde photon at a radial turn has its minimum at $p$ (dots). Photons arriving from infinity turn on the rising branch. Only above threshold does part of that branch lie inside the ergoregion.}
\label{geom}
\end{figure*}

\textit{A quantity conserved at collisions.---}Summing Killing energies gives no upper bound on $E_{\rm esc}$ if a product left behind can carry negative energy. This is possible because the stationary Killing field $\partial_t$ becomes spacelike in the ergoregion. We seek a future-directed causal field $X$ that extends the energy measured at infinity into this region as a nonnegative quantity $\F=-p_\mu X^\mu$. Linearity preserves its sum at collisions. If $\F$ cannot increase along geodesics, that sum bounds the energy still recoverable at infinity.

Set $X=\partial_t$ for $r\ge2$ [Fig.~\ref{geom}(a)]. Inside this sphere, on the equator, we choose the inward null direction of zero Killing energy, which separates positive from negative energies. We normalize $X$ to match $\partial_t$ at $r=2$ and extend it to all latitudes (Sec.~S1 \cite{sm}).

Write $\Delta=r^2-2r+a^2$, $\Sigma=r^2+a^2\cos^2\theta$ and $d=\sqrt{\Delta}$. With $b_0=\sqrt{a^2-\Delta}$, we obtain for $h<r<2$
\begin{equation}
 X=\frac{2a\partial_t+(2-r)\partial_\phi}{rd}
       -\frac{b_0d}{r^2}\partial_r,\qquad
 \F=-p_\mu X^\mu .
 \label{field}
\end{equation}
This field matches $\partial_t$ at $r=2$. Inside it is future directed with
\begin{equation}
 -X^2=\frac{\Delta\cos^2\theta}{r^4\Sigma}
 [r^4-a^2 b_0^2\cos^2\theta]\ge0 .
 \label{norm}
\end{equation}
Hence $\F\ge0$, vanishing only for equatorial null momenta parallel to $X$. In particular $e<0$ implies $\F>0$.

\textit{Transport between collisions.---}To test the remaining property, we separate radial motion from the conserved combination $U=L-ae$. With the radial factor $J=a/r^2$, Eq.~(\ref{field}) becomes
\begin{equation}
\begin{aligned}
 &U=L-ae,\quad W=(r^2e-aU)/d,\quad H=\Sigma p^r/d,\\
 &\F=J(W+\ell H+\tau U),\quad
 \ell=b_0/a,\quad \tau=d/a .
\end{aligned}
 \label{transport}
\end{equation}
In the Carter frame $W/\sqrt{\Sigma}$ and $H/\sqrt{\Sigma}$ are the local energy and radial momentum. The conserved $U$ gives the azimuthal momentum $U/\sqrt{\Sigma}$ on the equator. Throughout, $e=J(\tau W+U)$.

Divide by $W>0$ to separate direction from energy scale. Put $y=H/W$, $z=U/W$ and $\widehat F=\F/(JW)=1+\ell y+\tau z$. The mass shell gives $|y|\le1$ and $z\le\sqrt{1-y^2}$ (Sec.~S1 \cite{sm}). Off the equator $z$ can fall below $-\sqrt{1-y^2}$, so we must also treat directions outside the unit disk.

At fixed $e,L$ the radial derivative is $W'=-AW+BU$. The transport coefficients are
\begin{equation}
 A=\frac{r-1}{\Delta}-\frac2r,\quad B=\frac{2a}{rd},\quad
 Q=A+B\tau,\quad N=B+A\tau .
 \label{ab}
\end{equation}
The special case $U=W$ describes a prograde equatorial photon at a radial turn. Here $W^\prime=-(A-B)W$, linking the transport coefficients to the photon orbit \cite{teo,gren,gralla,comp}. Solving for the impact parameter $b=L/e$ at the turn gives $b_+(r)=a+r^2/(a+d)$ and $b_+'=-r^2d(A-B)/(a+d)^2$. The minimum of $b_+$ separates apocenters from periapsides [Fig.~\ref{geom}(b)]. For $a\le a_c$, $r\Delta(A-B)=-r^2+3r-2a^2-2ad$ decreases strictly from the horizon to $r=2$, where it equals $2-4a^2\ge0$. Thus $A>B>0$ throughout $h<r<2$. At larger spins this ordering reverses just inside $r=2$.

In Mino time $\dot x^\mu=\Sigma p^\mu$ \cite{mino}, a particle of mass $m$ obeys $\dot r=dH$ and $\dot H=d(WW'-rm^2)$ \cite{carter}. Differentiating Eq.~(\ref{transport}) with $J'/J=-B\tau$, $\tau'=\tau Q$ and $\ell^2+\tau^2=1$ gives
\begin{equation}
\begin{aligned}
 \frac{\ell\dot{\F}}{JdW^2}
  &=-(Q-Nz)\widehat F+\tau N(1-y^2-z^2)\\
  &\quad-\ell^2rm^2/W^2 .
\end{aligned}
 \label{sign}
\end{equation}

For $0<a\le a_c$ set $\Gamma=\sqrt{A^2-B^2}$. Since $Q^2-N^2=\ell^2\Gamma^2$, Cauchy's inequality gives
\[
 Nz+\ell\Gamma|y|\le N\sqrt{1-y^2}+\ell\Gamma|y|\le Q .
\]
For $y^2+z^2\ge1$, the second term in Eq.~(\ref{sign}) is nonpositive. The first is at most $-\ell\Gamma|y|\widehat F$. Inside the disk, add $\ell\Gamma|y|\widehat F$ to the first two terms. The $z^2$ terms cancel, leaving an affine function of $z$ at fixed $y$. It is nonpositive at both endpoints $z=\pm\sqrt{1-y^2}$, where $\widehat F\ge0$ by $\ell^2+\tau^2=1$. Interpolating and using $\dot r=dWy$ gives, in both regions,
\begin{equation}
 \dot{\F}\le-\Gamma|\dot r|\F-J\ell d\,r m^2 .
 \label{strong}
\end{equation}
No division by $e$ or $H$ is needed, so the bound includes zero and negative energies \cite{grib} and radial turns. Continuity joins it to $\F=e$ outside.

For $a>a_c$, a tangential prograde equatorial photon just inside $r=2$ has $y=0$, $z=1$ and $B>A$. Equation~(\ref{sign}) gives $\dot{\F}/(JdW^2)=\ell(B-A)>0$. Monotonicity fails precisely when the photon orbit enters the ergoregion and incident photons can turn there.

\textit{Energy returned to infinity.---}Return to $0<a\le a_c$. Every intermediate particle brings no more $\F$ to its next collision than it received at production. Let $\mathcal B$ contain all incoming and internal legs and $\mathcal T$ the final products. Start each input at $r\ge2$ and evaluate each product at its last reaction. Summing over collisions gives
\[
 E_{\rm in}=\sum_{i\in\mathcal T}\F_{i,\rm last}
 +\sum_{j\in\mathcal B}(\F_{j,\rm start}-\F_{j,\rm end}).
\]
Each escape contributes $e_i\le\F_{i,\rm last}$. Every difference is nonnegative, so $E_{\rm esc}\le E_{\rm in}$ including all preparation costs.

Equality is attainable far away, where two nearly tangential photons on opposite scattering orbits can both escape after a small deflection in their center-of-momentum frame.

\textit{Collisions confined to the ergoregion.---}For reactions strictly inside the ergoregion, inputs and escaping products must cross $r=2$. A second linear comparison assigns the two limiting incident directions equal weight per unit energy. If a particle crosses this sphere and returns freely, the comparison quantity upon reentry cannot exceed its value at exit (Sec.~S4 \cite{sm}). One equatorial photon collision approaches the resulting bound. Thus for $a\le a_c$,
\[
 \sup_{\rm finite\ networks}\eta=\sup_{\rm one\ collision}\eta
 \quad\text{(ergoregion collisions)}.
\]
Excluding spectators, the supremum [Eq.~(S17) \cite{sm}] is below unity for $a<a_c$ ($0.2583$ at $a=0.5$) and unity at threshold.

\textit{Energy entering the hole.---}Allow collisions anywhere again. Possible bound remnants \cite{las} require a separate estimate of $E_H$. For $h<r<2$, $A>B$ and $z\le1$ imply
\begin{equation}
 \dot H=dW^2(-A+Bz-rm^2/W^2)<0 .
 \label{radial}
\end{equation}
If $H\le0$ at $r_i<2$, then $H$ soon becomes strictly negative and stays bounded away from zero. Since $\int_h^{r_i}\mathrm dr/\sqrt{\Delta}$ is finite, the particle reaches the horizon in finite Mino time unless it collides again. A noncaptured final particle produced inside must therefore start outward. Subtracting $e=J(\tau W+U)$ from Eq.~(\ref{transport}) at that event gives
\begin{equation}
 \F-e=J[(1-\tau)(W-U)+\ell H]\ge0 .
 \label{out}
\end{equation}
Outside, $\F=e$. Subtracting the energies of all noncaptured products $\mathcal O$ leaves, for the captured set $\mathcal C$,
\begin{equation}
 E_H=E_{\rm in}-\sum_{i\in\mathcal O}e_i
 \ \ge\sum_{i\in\mathcal C}\F_{i,\rm last}\ge0 .
 \label{capture}
\end{equation}
Any negative-energy capture makes the final inequality strict. In Sec.~S5 \cite{sm} a photon deposits $-0.001$ but its companion deposits $1.001$.

\begin{figure}[t]
\centering
\includegraphics[width=\columnwidth]{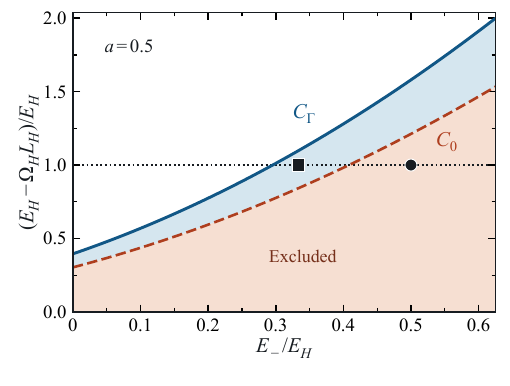}
\caption{Negative-energy capture at $a=0.5$ and $E_H>0$. The dashed bound [Eq.~(\ref{charge})] excludes pair~I (circle). The stronger solid bound also excludes pair~II (square). Both have $L_H=0$ (dotted line). Points above both curves need not be attainable.}
\label{pairs}
\end{figure}

\begin{figure*}[t]
\centering
\includegraphics[width=\textwidth]{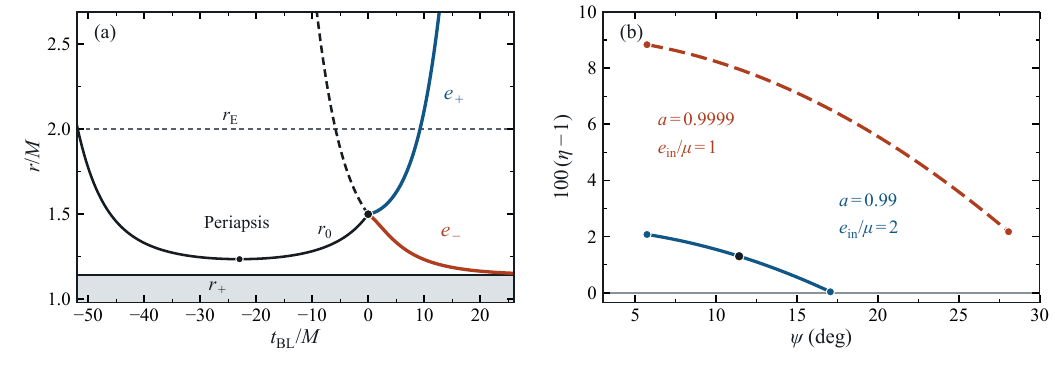}
\caption{Energy extraction in one equal-mass elastic collision. (a) At $a=0.99$ and $\tan(\psi/2)=0.10$ ($\psi$ measured from the prograde direction in the center-of-momentum frame), one particle turns at $r=1.2353M$ and meets the infalling particle (dashed) at $r_0=1.5M$. The positive-energy product escapes and the negative-energy product falls in. Time is the Boyer--Lindquist time measured from the collision. (b) Percentage gain versus $\psi$ at fixed incident conditions for each curve. The black dot corresponds to (a). The intervals shown were verified in Sec.~S6 \cite{sm}.}
\label{gain}
\end{figure*}

\textit{Negative-energy capture.---}We now bound the negative contribution at fixed absorbed energy $E_H$ and angular momentum $L_H$. Each crossing has positive horizon-generator energy $g_i=e_i-\Omega_H L_i$, where $\Omega_H=a/(2h)$ is the horizon angular velocity. The necessary condition $E_H-\Omega_H L_H\ge0$ ignores preparation.

To retain preparation costs at the horizon, compensate for $\F=O(d)$ there (Sec.~S2 \cite{sm}). By Eq.~(\ref{strong}), $w\F$ remains nonincreasing in either direction if $w>0$ and $|(\log w)'|\le\Gamma$. Choosing $-(\log w)'=A-B\le\Gamma$ with $w(2)=1$ gives
\begin{equation}
 w_{\mathrm b}=\frac{a(r-a^2+ad)^2}{4d}\qquad (h<r<2)
 \label{weight}
\end{equation}
and we take $w_{\rm b}=1$ outside. Since $w_{\mathrm b}\ge1$, Eq.~(\ref{capture}) holds with $w_{\mathrm b}\F$ in the captured sum.

For particle $i$, define $\mathcal K_i$ by $H_i^2=W_i^2-\mathcal K_i-m_i^2r^2$ and set $S_{h,i}=\mathcal K_i+m_i^2h^2$. Rationalizing $W_i+\ell H_i$ on the inward branch gives (Sec.~S2 \cite{sm})
\begin{equation}
 \lim_{r\downarrow h}w_{\mathrm b}\F_i
 =\frac{(1-a^2)[h^4e_i^2+a^2(S_{h,i}-U_i^2)]}{16h g_i}
 \ge C_0\frac{e_i^2}{g_i},
 \label{limit}
\end{equation}
where $S_{h,i}-U_i^2\ge-a^2e_i^2$ and $C_0=h(h-1)^3/4$. Transporting the weighted bound to the horizon gives $E_H\ge C_0\sum_{i\in\mathcal C} e_i^2/g_i$. Let $E_-$ be the sum of $|e_i|$ over negative-energy captures. Applying Cauchy's inequality to $|e_i|/\sqrt{g_i}$ and $\sqrt{g_i}$, with $\sum_{i\in\mathcal C}|e_i|=E_H+2E_-$ and $\sum_{i\in\mathcal C}g_i=E_H-\Omega_H L_H$, yields
\begin{equation}
 E_H(E_H-\Omega_H L_H)\ge C_0(E_H+2E_-)^2 .
 \label{charge}
\end{equation}
Using the full decay rate $\Gamma$ raises the coefficient to $C_\Gamma$ (Sec.~S2 \cite{sm}). For $E_H>0$,
\[
 \frac{E_H-\Omega_H L_H}{E_H}
 \ge C\left(1+2\frac{E_-}{E_H}\right)^2,\qquad C=C_0\ \text{or}\ C_\Gamma.
\]
Neither coefficient is assumed optimal.

Horizon totals alone cannot determine which capture sets can be prepared from infinity. At $a=0.5$ two photons from infinity can merge at $r=8$ into a massive particle delivering $(E_H,L_H)=(1,0)$ with $E_-=0$ (Sec.~S2 \cite{sm}). Both photon pairs in Fig.~\ref{pairs} have these totals. Each photon can fall in from $r=1.87$.

Pair~I has $(e,L)=(-1/2,-5)$ and $(3/2,5)$, violating Eq.~(\ref{charge}). Pair~II, $(-1/3,-4)$ and $(4/3,4)$, passes it. Replacing $C_0$ by $C_\Gamma$ lowers the bound on $E_-/E_H$ from $0.4083$ to $0.2955$, excluding $1/3$. Neither pair can constitute the complete capture set.

\textit{One collision above threshold.---}At any spin, if every reaction occurs at $r\le R\le p$, one equatorial collision at $R$ can approach the supremum over finite sequences, even if particles cross $R$ and return (Sec.~S4 and Fig.~S1 \cite{sm}). This supremum is below unity for $R<p$ and unity at $R=p$. Net extraction therefore requires at least one collision at a radius greater than that of the prograde equatorial photon orbit.

Above threshold the interval $p<r<2$ opens [Fig.~\ref{geom}]. The near-horizon efficiency bound below unity for equal-mass elastic scattering assumes two ingoing particles \cite{har16}. We let one turn first \cite{schnitt,lp}.

Choose equatorial radii $p<x_0<r_0<2$. Normalize $E_{\rm in}=1$. Each input has energy $1/2$, mass $\mu$ and $L/e=b_+(x_0)$. For small positive $\mu$ the outer turn lies between $x_0$ and $r_0$, allowing a collision at $r_0$ with opposite radial velocities.

At $r_0$ let $W,U$ denote totals. Since radial momenta cancel, the center-of-momentum frame moves azimuthally at speed $U/W$ relative to the Carter frame. With $S=W^2-U^2$, elastic scattering preserves each particle's speed $\chi=\sqrt{1-4\mu^2r_0^2/S}$ in that frame. Emit the outward product at angle $\psi$ to the prograde axis. Boosting back and using $e=J(\tau W+U)$ for each product gives
\begin{equation}
 e_\pm=\frac12\left[1\pm\chi\cos\psi\,
 \frac{aW+d(r_0)U}{r_0^2}\right].
 \label{elastic}
\end{equation}
The factor multiplying $\chi\cos\psi$ exceeds unity because $d(r_0)W+aU=r_0^2$ and $[a-d(r_0)](W-U)>0$. Since $\chi\to1$ as $\mu\to0$ at fixed $x_0,r_0$, small positive $\mu,\psi$ give $e_+>1$ and $e_-<0$. At $\mu=\psi=0$ the positive-energy photon starts at a simple periapsis on the rising branch of $b_+$. For small positive $\mu,\psi$, the radial potentials satisfy $(\mathcal R_+/r)'>0$ outside $r_0$ and $\mathcal R_-'<0$ between $r_0$ and the horizon (Sec.~S3 \cite{sm}). Neither orbit turns again. The positive-energy particle escapes and the negative-energy particle crosses the horizon. These outcomes persist on an open set of local collision data satisfying the mass-shell and four-momentum constraints, including unequal incident energies and inclined motion.

In Fig.~\ref{gain} the specific incident energy is 2 at $a=0.99$. At $a=0.9999$ marginally bound inputs yield over $2.17\%$ throughout $0.05\le\tan(\psi/2)\le0.25$ (Sec.~S6 \cite{sm}).

As $a\downarrow a_c$, the family in Sec.~S3 \cite{sm} has $\eta-1\sim(11/192)(2-p)^3$ while the specific incident energy diverges as $2(2-p)^{-5/2}$. This scaling describes only that family.

\textit{Discussion.---}Above threshold an incident particle can turn inside the ergoregion. At or below threshold, a collision can still supply an outgoing particle, but the preparation cost offsets any subsequent gain.

If the hole captures a negative-energy particle in this regime, it gains energy even if some products remain bound. The hole can still lose angular momentum. For stationary kinetic matter with conserved, horizon-regular stress and no internal boundaries, Sec.~S6 \cite{sm} excludes positive net outward energy flux using methods related to Vlasov estimates \cite{abj}.

The threshold applies to neutral particles supplied from infinity. External forces and preexisting bound populations can change the accessible orbits. In a magnetosphere the plasma exchanges energy and momentum with electromagnetic fields \cite{par,comi}. Such exchange allows negative-energy plasmoids to form even at low spin \cite{mag}. Spin-dependent forces \cite{maeda} also lie outside our assumptions. For geodesic particles above threshold, the maximum efficiency of unrestricted sequences and the rate of favorable encounters in a given population \cite{ban,will,dm} remain open.

\medskip
This work was supported by the National Key R\&D Program of China under Grant No.~2024YFC2207500 and the National Natural Science Foundation of China under Grant No.~12405060.

\par\medskip\begin{samepage}\noindent\textit{AI Use Disclosure.---}The authors specified the model and verification tasks and used OpenAI Codex (GPT-6) to assist with derivations, programming, plotting, and drafting. They personally checked the key derivations, the results of numerical reruns, and the figures. The authors take full responsibility for the manuscript.\par\end{samepage}

\noindent\begin{minipage}{\columnwidth}
\textit{Data availability.---}The numerical data, verification scripts, and plotting code are archived on \href{https://doi.org/10.5281/zenodo.25591227}{Zenodo} \cite{data} and available on \href{https://github.com/CHKhust/kerr-penrose-threshold/releases/tag/v3.2}{GitHub (v3.2)}.
\end{minipage}

\clearpage
\onecolumngrid
\pagestyle{plain}
\setcounter{equation}{0}
\setcounter{figure}{0}
\setcounter{table}{0}
\renewcommand{\theequation}{S\arabic{equation}}
\renewcommand{\thefigure}{S\arabic{figure}}
\renewcommand{\thetable}{S\arabic{table}}
\renewcommand{\theHequation}{supp.\arabic{equation}}
\renewcommand{\theHfigure}{supp.\arabic{figure}}
\renewcommand{\theHtable}{supp.\arabic{table}}
\pdfbookmark[0]{Supplemental Material}{supplement}
\hypertarget{suppstart}{}
{\centering\large\bfseries Supplemental Material\par}
\medskip
\setlength{\parindent}{1.15em}
\setlength{\emergencystretch}{1.4em}
\raggedbottom
\displaySpacing
\setlength{\parskip}{2.3pt}
\setlength{\baselineskip}{12.35pt}

\hypertarget{sec:s1}{}%
\pdfbookmark[1]{Monotonicity of the comparison quantity}{part1}
{\noindent\large\bfseries S1\quad Monotonicity of the comparison quantity\par}\smallskip

We use signature $(-,+,+,+)$, $G=c=M=1$, and $0<a<1$. Equation numbers without an S refer to the Letter. We prove the transport inequality at and below $a_c$. Section~\hyperlink{sec:s2}{S2} applies it to the horizon, and Sec.~\hyperlink{sec:s3}{S3} constructs an extracting collision above $a_c$. Sections~\hyperlink{sec:s4}{S4}--\hyperlink{sec:s6}{S6} give a restricted efficiency bound, two examples, and a stationary flux result.

Write $p_\theta$ for the covariant polar momentum and $m$ for the rest mass. For $h<r<2$, the components of a future-directed momentum in the orthonormal Carter frame are $(W,H,p_\theta,V)/\sqrt{\Sigma}$, with $W>0$ and $V=L/\sin\theta-ae\sin\theta$. Expressions on the axis denote regular limits. The mass shell and the definition $(y,z)=(H,U)/W$ give
\begin{equation}\label{eq:shell}
 W^2=H^2+V^2+p_\theta^2+m^2\Sigma,\qquad
 z=\frac{r^2\sin\theta}{\Sigma}\frac{V}{W}-\frac{ad\cos^2\theta}{\Sigma}.
\end{equation}
Thus $z\le\sqrt{1-y^2}$, but the opposite bound can fail off the equator. For equatorial motion the inward photon with $e=0$ has $(y,z)=(-\ell,-\tau)$, since $r^2e=dW+aU$. The linear form $W+\ell H+\tau U$ vanishes in this direction and is nonnegative throughout the equatorial disk. Multiplication by $a/r^2$ makes it equal to $e$ at $r=2$, giving Eq.~(2).

Contracting $X$ with the Kerr metric yields Eq.~(3). The bracket there is positive because $r>1>a$ and $b_0\le1$. Since $\nabla t$ is timelike outside the horizon, $X^t>0$ fixes the future orientation. To check the sign of $\widehat F=\mathcal F/(JW)$ directly, let $k=r^2\sin\theta/\Sigma$ and $\delta=ad\cos^2\theta/\Sigma$. Equation~(\ref{eq:shell}) and Cauchy's inequality give
\begin{equation}\label{eq:positivity}
 1-k^2-\frac{2\delta}{\tau}
 =\frac{\cos^2\theta(r^4-a^4\cos^2\theta)}{\Sigma^2}\ge0,\qquad
 \widehat F\ge1-\sqrt{\ell^2+\tau^2 k^2}-\tau\delta\ge0.
\end{equation}
The last step uses $1-\sqrt{1-x}\ge x/2$ with $x=\tau^2(1-k^2)$.

The separation constant is $\mathcal K=p_\theta^2+V^2+m^2a^2\cos^2\theta$. For an affine parameter $\lambda_{\rm aff}$ with $p^\mu=\mathrm dx^\mu/\mathrm d\lambda_{\rm aff}$, set $\mathrm d\lambda=\mathrm d\lambda_{\rm aff}/\Sigma$. The Mino-time Hamiltonian on the mass shell and the radial equations are
\begin{equation}\label{eq:hamilton}
 2\mathcal H=\Delta p_r^2-W^2+\mathcal K+m^2r^2=0,\qquad H=d p_r,
\end{equation}
\begin{equation}\label{eq:radial}
 \dot r=dH,\qquad \dot p_r=WW'-(r-1)p_r^2-rm^2,\qquad \dot H=d(WW'-rm^2).
\end{equation}
These equations remain regular at radial turns. Substituting them and $\ell'=-\tau^2Q/\ell$ into the derivative of Eq.~(4) gives
\begin{equation}\label{eq:derivative}
 D=\frac{\dot{\mathcal F}}{JdW^2}
 =-B\tau y\widehat F+(-A+Bz)(y+\ell)-\frac{\tau^2 Q}{\ell}y^2+\tau Qyz-\ell rm^2/W^2.
\end{equation}
Multiplying by $\ell$ and using $\ell^2+\tau^2=1$ gives Eq.~(6). Independently, with $k^\mu=\Sigma p^\mu$, one obtains the same $\dot{\mathcal F}$ from $-k^\mu k^\nu(\mathcal L_X g)_{\mu\nu}/(2\Sigma)$. Only $X^r\partial_r g_{\mu\nu}$ and $2g_{\alpha(\mu}\partial_{\nu)}X^\alpha$ contribute. Equation~(\ref{eq:shell}) eliminates $p_\theta^2$.

For $0<a\le a_c$, the expression $D+\Gamma|y|\widehat F+\ell rm^2/W^2$ is affine in $z$ at fixed $y$. At $z=\pm\sqrt{1-y^2}$ it is nonpositive by $Nz+\ell\Gamma|y|\le Q$ and $\widehat F\ge0$, even if an endpoint is inaccessible at the specified mass. Interpolation covers the disk. Outside it, Eq.~(6) has the additional negative term $\tau N(1-y^2-z^2)$. This proves Eq.~(7). For $a>a_c$, a prograde tangent photon with $y=0$ and $z=1$ gives $D=\ell(B-A)>0$ just inside $r=2$.

To sum over reactions for $0<a\le a_c$, choose a positive, locally absolutely continuous radial weight $w$ with $w=1$ for $r\ge2$ and $|(\log w)'|\le\Gamma$ inside. Where $\mathcal F>0$, Eq.~(7) gives $\dot Z/Z\le(\log w)^\prime\dot r-\Gamma|\dot r|\le0$ for $Z=w\mathcal F$. At a zero of $\mathcal F$, $\dot Z=w\dot{\mathcal F}\le0$ in the inner region. Start each incoming leg at $r\ge2$ before its first collision. Count every terminal particle at its last reaction. Summing local conservation gives
\begin{equation}\label{eq:sum}
 E_{\rm in}=\sum_{\rm terminal}Z_{\rm last}
 +\sum_{\rm incoming,\,internal}(Z_{\rm start}-Z_{\rm end}).
\end{equation}
Coincident reactions can be combined. On compact exterior segments the radial motion is analytic, so contacts with $r=2$ are isolated unless $r$ stays there, in which case $Z=e$. Continuity covers tangencies. Counting bound or asymptotically trapped particles at production avoids taking a late-time limit.

\clearpage
\begingroup
\setlength{\baselineskip}{11.95pt}
\setlength{\parskip}{1.5pt}
\setlength{\abovedisplayskip}{4.6pt plus 1pt minus 1pt}
\setlength{\belowdisplayskip}{4.6pt plus 1pt minus 1pt}

\hypertarget{sec:s2}{}%
\pdfbookmark[1]{Bounds on the energy absorbed by the horizon}{part2}
{\noindent\large\bfseries S2\quad Bounds on the energy absorbed by the horizon\par}\smallskip

For $0<a\le a_c$, Eq.~(8) forces an inward terminal particle at $h<r<2$ to reach $h$ in finite Mino time. The affine interval is finite as well because $\Sigma$ is bounded. Here we drop the particle index $i$. A crossing requires $g=e-\Omega_H L>0$. Equality would make the momentum tangent to the null generator. Equivalently, write $P=r^2e-aU$ and $S_r=\mathcal K+m^2r^2$. If $P_h=2hg=0$ and $S_h>0$, then $P^2-\Delta S_r<0$ just outside $h$. If also $S_h=0$, the mass shell forces $e=L=0$ and the exterior momentum vanishes.

For $0\le f\le\Gamma$, let $w_f(r)=\exp[\int_{\min(r,2)}^2 f(x)\,\mathrm dx]$. On each noncaptured terminal leg $w_f\mathcal F_{\rm last}\ge e$ by Eq.~(9) and positivity. Subtracting these energies in Eq.~(\ref{eq:sum}) gives $E_H\ge\sum_{\mathcal C}w_f(r_{\rm last})\mathcal F_{\rm last}$, where $\mathcal C$ contains all captures. Each term can only decrease on the way to the horizon.

For $f=A-B$, differentiation verifies the weight $w_{\mathrm b}$ in Eq.~(11), with $w_{\mathrm b}(2)=1$ and $\lim_{r\downarrow h}d w_{\mathrm b}=c_h=ah^2(1-a^2)/4$. On the inward branch $H=-\sqrt{P^2-d^2S_r}/d$. The terms in $W+\ell H$ of order $1/d$ cancel. To keep the first surviving term, rationalize the difference,
\begin{equation}\label{eq:root}
 \frac{W+\ell H}{d}=\frac{P^2/a^2+\ell^2S_r}{P+\ell\sqrt{P^2-d^2S_r}},
\end{equation}
\begin{equation}\label{eq:horizon}
 \lim_{r\downarrow h}w_{\mathrm b}\mathcal F
 =\frac{ac_h}{h^2}\left(\frac{P_h}{2a^2}+\frac{S_h}{2P_h}+\frac Ua\right).
\end{equation}
The right side of Eq.~(\ref{eq:root}) is finite since $P_h>0$. Thus $\mathcal F=O(d)$, explaining the $1/d$ weight. Substitution of $P_h+aU=h^2e$ gives the equality in Eq.~(12).

To check the limit in regular coordinates, define $\mathrm dv=\mathrm dt+(r^2+a^2)\,\mathrm dr/\Delta$ and $\mathrm d\tilde\phi=\mathrm d\phi+a\,\mathrm dr/\Delta$. In these ingoing coordinates,
\begin{equation}\label{eq:ingoing}
 (X^v,X^r,X^\theta,X^{\tilde\phi})=\frac d{r^2}
 \left(\frac{2r}{a+b_0}-b_0,-b_0,0,-\frac{b_0}{a+b_0}\right).
\end{equation}
The radial component of the momentum covector tends to $S_h/(2P_h)$. Contracting with $-w_{\mathrm b}X$ gives $c_h[(h/a-a)e+L/2+aS_h/(2P_h)]/h^2$, in agreement with Eq.~(\ref{eq:horizon}). At the crossing,
\begin{equation}\label{eq:squares}
 S_h-U^2+a^2e^2=p_\theta^2+L^2\cot^2\theta+a^2e^2\sin^2\theta+m^2\Sigma_h\ge0.
\end{equation}
This proves Eq.~(12) for either sign of $e$ and for $e=0$. For a nonempty set of captures, every $g_i>0$. Thus
\[
 E_H\ge C_0\sum_{i\in\mathcal C}\frac{e_i^2}{g_i}
 \ge C_0\frac{\bigl(\sum_{i\in\mathcal C}|e_i|\bigr)^2}{\sum_{i\in\mathcal C}g_i}
 =C_0\frac{(E_H+2E_-)^2}{E_H-\Omega_H L_H}.
\]
The second inequality is Cauchy's inequality. If no particle enters the hole, both sides of Eq.~(13) vanish.

Choosing $f=\Gamma$ multiplies every horizon limit by the same factor. Equation~(13) therefore holds with
\begin{equation}\label{eq:stronger}
 C_\Gamma=C_0\exp\!\left[\int_h^2\left(B-\frac{B^2}{A+\Gamma}\right)\mathrm dr\right]>C_0.
\end{equation}
The integrand $\Gamma-(A-B)$ is positive inside and bounded by $B=O((r-h)^{-1/2})$. At $a=0.5$, $C_0\simeq0.303005$ and $C_\Gamma\simeq0.395015$. For an escaping particle with minimum radius $r_*$ after its last reaction, apply $w_\Gamma\mathcal F$ down to $r_*$ and $\mathcal F/w_\Gamma$ thereafter. This gives $w_\Gamma(r_*)^2 e\le w_\Gamma(r_{\rm last})\mathcal F_{\rm last}$. An earlier particle's minimum radius cannot replace $r_*$.

For $E_H>0$ and $G_H=E_H-\Omega_H L_H$, the strengthened bound gives $E_-\le(\sqrt{E_H G_H/C_\Gamma}-E_H)/2$. The same bound, together with $(E_H+2E_-)^2\ge8E_HE_-$, implies $G_H\ge8C_\Gamma E_-$. The generator condition alone gives neither restriction.

For the photon pairs in Fig.~2 at $a=1/2$ and $R=1.87$, the individual $g_i$ are $(0.169873,0.830127)$ and $(0.202565,0.797435)$. With $P_R=P(R)$ and $\Delta_R=\Delta(R)$, all four satisfy $P_*=\min(P_h,P_R)>0$ and $P_*^2-\Delta_R U^2>0.2368$, so every inward photon reaches the horizon. Both pairs have $(E_H,L_H)=(1,0)$. Pair~I violates Eq.~(13) since $4C_0>1$. Pair~II passes it since $25C_0/9<1$. To exclude pair~II analytically, use
\[
 \frac BA=\frac{2ad}{-r^2+3r-2a^2}\le\frac13,\qquad
 \int_h^2 B\,\mathrm dr=2\left[\log\frac{r-a^2+ad}{r}\right]_h^2=\log(4/3).
\]
Equation~(\ref{eq:stronger}) then gives $C_\Gamma\ge C_0(4/3)^{2/3}>9/25$. These exclusions concern complete capture sets.

The same totals are attainable with $E_-=0$. At $r=8$ merge two inward equatorial photons with $e=1/2$ each and $L/e=\pm1$. Both arrive from infinity since $x^3-3x/4+2(L/e-a)^2>0$ for $x\ge h$. Their sum is inward with $e=1$, $L=0$ and $m^2\simeq0.0155491$. Its radial potential $\mathcal R(x)=(\mathrm dx/\mathrm d\lambda)^2$ at radius $x$ obeys $\mathcal R(x)/x=(1-m^2)(x^3+a^2x)+2m^2x^2+2a^2>0$ down to the horizon. This particle delivers the same $(E_H,L_H)$ as either excluded pair. The difference lies in how the energy is divided among the captures.
\par
\endgroup
\clearpage

\hypertarget{sec:s3}{}%
\pdfbookmark[1]{Equal-mass elastic scattering above threshold}{part3}
{\noindent\large\bfseries S3\quad Equal-mass elastic scattering above threshold\par}\smallskip

We construct a collision in which both incident particles come from infinity, one after a radial turn. The construction gives a net energy gain for every $a_c<a<1$. We first identify where the particles can meet and then verify the full orbits of all four particles.

Use $x$ for the radial coordinate along an orbit, $b=L/e$ for $e\ne0$ and $d(x)=\sqrt{\Delta_x}$. For a particle of mass $\mu$ on the equator, $\dot x^2=\mathcal R(x)$. To find where a prograde photon can turn, we set $\mu=0$ and solve $\mathcal R(x)=0$ for $b$. The radial potential and the prograde branch are
\begin{equation}\label{eq:potential}
 \mathcal{R}(x)=(x^2 e-aU)^2-\Delta_x(U^2+\mu^2 x^2),\quad
 b_+(x)=a+\frac{x^2}{a+d(x)},\quad \Delta_x=x^2-2x+a^2 .
\end{equation}
The sign of $b_+'(x)=xG(x)/[d(x)(a+d(x))^2]$ is set by $G(x)=x^2-3x+2a^2+2ad(x)$. For $a>a_c$, $G(h)<0<G(2)$ and $G'=2x-3+2a(x-1)/d(x)>0$ for $x>h$. The unique zero is the prograde photon radius $p=2+2\cos[(2/3)\arccos(-a)]$. Choose the reference photon turn $x_0$ and collision $r_0$ so that $p<x_0<r_0<2$. Normalize the total incident energy to unity and give each particle energy $1/2$ and impact parameter $b_+(x_0)$. At $r_0$, their \emph{total} components are $U=b_+(x_0)-a$ and $W=(r_0^2-aU)/d(r_0)$. Since $b_+(r_0)>b_+(x_0)$, we have $W>U>0$.

At the collision, multiply the orthonormal Carter components by $r_0$ and use the order $(W,H,U)$. In the center-of-momentum frame each incident particle has energy $\sqrt S/(2r_0)$, where $S=W^2-U^2$. Their common speed is $\chi=\sqrt{1-4\mu^2r_0^2/S}$. Choose opposite final momenta, with the outward momentum making an angle $\psi$ to the azimuthal axis. The azimuthal boost has speed $U/W$ and Lorentz factor $W/\sqrt S$. It gives scaled momenta $I_{1,2}$ for the inputs and $O_\pm$ for the products,
\begin{align}\label{eq:incoming}
 I_{1,2}&=\tfrac12(W,\ \pm\chi\sqrt{S},\ U),\\\label{eq:outgoing}
 O_\pm&=\tfrac12(W\pm\chi U\cos\psi,\ \pm\chi\sqrt{S}\sin\psi,\ U\pm\chi W\cos\psi).
\end{align}
The upper sign selects the outward particle in each pair. Both pairs sum to $(W,0,U)$. After division by $r_0$, all four momenta are future directed with squared mass $\mu^2$. Applying $r_0^2 e=d(r_0)W+aU$ to each product gives Eq.~(14). Since $(aW+d(r_0)U)^2/r_0^4=1+(2-r_0)S/r_0^3>1$, sufficiently small positive $\mu$ and $\psi$ give $e_+>1$, $e_-<0$ and nonzero radial velocities.

In the radial potentials (\ref{eq:potential}) and (\ref{eq:cubic}), $e$ and $U$ refer to one particle. At $\mu=0$ each incident orbit has $\mathcal{R}(x_0)=0$ and $\mathcal{R}(r_0)>0$. For small $\mu>0$ the first value becomes negative and the second remains positive. The polynomial
\begin{equation}\label{eq:cubic}
 \mathcal{R}(x)/x=(e^2-\mu^2)x^3+2\mu^2x^2-(2aeU+U^2+a^2\mu^2)x+2U^2
\end{equation}
is strictly convex for $e>\mu$ and $x>0$. The root between $x_0$ and $r_0$ is therefore simple and outermost. Both particles can reach $r_0$ from infinity. Adjusting the launch times and azimuths lets one meet the other on its return from periapsis.

At $\mu=\psi=0$ the positive-energy product has $b=b_+(r_0)$ and a simple periapsis at $r_0$, since $b_+'(r_0)>0$ implies $\mathcal{R}'(r_0)>0$. For small positive $\mu,\psi$, the derivative of $\mathcal{R}/x$ at $r_0$ stays positive. Convexity then guarantees escape. For the other product, $e<0$ makes $P=x^2e-aU$ increase inward from a positive value. Thus $\mathcal{R}'=4xeP-\Delta_x'(U^2+\mu^2x^2)-2\mu^2x\Delta_x<0$ for $h<x\le r_0$. Its limiting apocenter is simple, and for $\psi>0$ it moves inward to the horizon.

The simple incident roots persist under small perturbations. Away from them, the required radial signs are strict on compact intervals, including the horizon limit for the captured product. On the three unbounded orbits, $e^2-\mu^2>0$ controls the large-$x$ behavior. These properties persist off the equator because replacing $U^2$ in the second term of Eq.~(\ref{eq:potential}) by $\mathcal{K}$ changes the coefficients continuously. The gain therefore persists on an open set of local collision data subject to the mass-shell and four-momentum constraints. This statement assigns no probability to an encounter between independently launched particles.

To track the energy cost as the interval $p<r<2$ closes, take $\delta=2-p$, $a=(3-p)\sqrt{p}/2$, $x_0=p+\delta/4$, $r_0=p+3\delta/4$, $\mu=\delta^{5/2}/4$ and $\psi=\delta^{3/2}/4$. Return to the total components $W,U$. With $d=d(r_0)$ and $b_+''(p)\to3\sqrt{2}$, Taylor expansion gives $W-U=(a+d)[b_+(r_0)-b_+(x_0)]/d\sim3\sqrt{2}\,\delta^2/2$ and $S\sim12\delta^2$. Thus $(aW+dU)/r_0^2=1+3\delta^3/16+O(\delta^4)$. Combining $1-\chi\sim\delta^3/24$ and $1-\cos\psi\sim\delta^3/32$ with Eq.~(14) yields
\begin{equation}\label{eq:onset}
 e_+-1\sim\frac{11}{192}\delta^3,\qquad e_{\rm in}/\mu=2\delta^{-5/2}.
\end{equation}
At $r_0$ the incident radial potential is of order $\delta^2$. The limiting periapsis slope of the escaping product is of order $\delta$ because $G'(p)$ has a positive limit. Perturbing the coefficients by $O(\delta^3)$ preserves the sign. The orbit tests therefore hold along this family. Equation~(\ref{eq:onset}) describes this construction alone and gives no upper bound on the gain.

\clearpage

\hypertarget{sec:s4}{}%
\pdfbookmark[1]{Efficiency for restricted reaction sites}{part4}
{\noindent\large\bfseries S4\quad Recovery bounds for restricted collision sites\par}\smallskip

Assume $0<a\le a_c$ and require all reactions to occur strictly inside the ergoregion. We show that allowing repeated collisions leaves the supremum of the recovery ratio unchanged. Every incident particle counted in $E_{\rm in}$ participates in at least one reaction. We exclude freely scattered spectators from both energy sums. Otherwise a large spectator energy could drive the ratio arbitrarily close to unity.

Let $p$ and $q$ be the prograde and retrograde equatorial photon radii, respectively, with $p$ as in Sec.~\hyperlink{sec:s3}{S3} and $q=2+2\cos[(2/3)\arccos a]$. Write $w_s=(s-2)\sqrt{s+1}$. Comparing all finite networks with a single equatorial collision of two photons into two photons, both subject to the same restriction, we find
\begin{equation}\label{eq:restricted}
 \eta_{\rm erg}=\sup_{\rm finite\ networks}\eta=\sup_{\rm one\ \gamma\gamma\to\gamma\gamma}\eta=\left(\frac{w_q-w_p}{w_q+3w_p}\right)^2 .
\end{equation}
Since $q>p\ge2$, the supremum is below unity for $a<a_c$ and equals unity at $a=a_c$. At $a=0.5$ it is $0.258254$, compared with unity for unrestricted reaction sites. To bound all networks we relax the restriction to $r\le2$ at every vertex. Intermediate orbits may cross this sphere and return freely. The lower bound uses a collision strictly inside the ergoregion. The \hyperlink{sec:radius}{last part of S4} extends the argument to all spins for collisions at $r\le R\le p$.

Each incoming or escaping orbit connects the sphere $r=2$ to infinity and thus reaches both photon radii. Normalize its momentum to $e=1$, set $b=L/e$ and write $P_x=x^2-a(b-a)$ and $\Delta_x=\Delta(x)$. At $s=p,q$ the mass shell gives
$P_s\ge d(s)|b/\sin\theta-a\sin\theta|$.
Testing $b>a+p^{3/2}$ at $p$ and $b<a-q^{3/2}$ at $q$ rules out both ranges. In each range the absolute value is smallest at the equator. For each remaining $b$, we seek the tightest radial bound on $\mathcal K$ for photons. A stationary point of $P_x/d(x)$ at $x=s$ yields $b=b(s)$ and $K_c=[P_s/d(s)]^2$, where
\begin{equation}\label{eq:spherical}
 b(s)=a+\frac{s^2-2s\Delta_s/(s-1)}{a},\qquad K_c=\frac{4s^2\Delta_s}{(s-1)^2}.
\end{equation}
As $s$ increases from $p$ to $q$, $b(s)$ decreases from $a+p^{3/2}$ to $a-q^{3/2}$, since $b'=-2N_s/[a(s-1)^2]$ with $N_s=(s-1)^3+1-a^2>0$. At $s=s(b)$ the radial potential requires $\mathcal{K}+4m^2\le\mathcal{K}+s^2m^2\le K_c$. For $h<x<s$, the derivative of $P_x/d(x)$ is $a(x-1)[b-b(x)]/d(x)^3<0$. Thus $P_x/d(x)$ grows inward while $\sqrt{\mathcal K+m^2x^2}$ cannot grow inward. A particle arriving from infinity has no periapsis below $s$. At $r=2$ this yields
\begin{equation}\label{eq:directions}
 \begin{aligned}
 H_{\rm in}&\le-D(b)/a,\qquad H_{\rm esc}\ge D(b)/a,\\
 D(b)&=\sqrt{P_2^2-a^2K_c}=(s-2)\sqrt{B_s},\qquad B_s=(s+2)^2-\frac{4s\Delta_s}{(s-1)^2}.
 \end{aligned}
\end{equation}
Here $B_s>0$ follows from $\Delta_s<(s-1)^2$. Differentiating with respect to $b$ gives
\[
 D'=-\frac{a[2(s+1)+s(s-3)]}{(s-1)\sqrt{B_s}}<0,\qquad
 D''=-\frac{a^4(2+3s)}{N_s B_s^{3/2}}<0 .
\]
Here primes on $D$ denote derivatives in $b$. At the endpoints $s=p,q$ we have $D=2w_s$. Write $U_s=b(s)-a$ and $W_s=(4-aU_s)/a$ for these rays at $r=2$. To compare inputs with outputs we need a nonnegative linear form that penalizes inward motion. Take $W+\ell_c H-tU$ with a free parameter $0<t<1$ and $\ell_c=\sqrt{1-t^2}$. Since $W=4/a-U$ and $U=b-a$, its upper bound on incoming orbits is convex in $b$ and reaches its maximum on one of the two inward critical rays $I_p,I_q$. Its lower bound on escaping orbits decreases with $b$ and reaches its minimum on the outward prograde ray $O_p$.

To bound all mixtures of the two inputs, choose $t$ so that $I_p,I_q$ give the same value per unit energy. At $t=0$ the value on $I_p$ minus that on $I_q$, multiplied by $a$, is $\Phi(q,2)-\Phi(p,2)-a(p^{3/2}+q^{3/2})$, where $\Phi(s,x)=(s-x)\sqrt{x(x+2s)}$. Replacing $2$ by $h$ gives zero. Indeed the endpoint identity $P_x^2=\Phi(s,x)^2+\Delta_xU_s^2$ and $P_s>0$ imply $\Phi(s,h)=h^2-aU_s>0$. Since $\partial_x\partial_s\Phi=3s^2/[\sqrt{x}(x+2s)^{3/2}]>0$, the difference at $r=2$ is positive. It decreases strictly with $t$ and is negative at $t=U_p/W_p$, where the prograde value vanishes (by continuity for $p=2$). Call the unique matching value $t_2$.

To transport this form, keep its zero along an inward equatorial photon with fixed $U/e=c$. At $r=2$ that photon obeys $U/W=t_2$, so $c=4t_2/[a(1+t_2)]<p^{3/2}$. For $h<r\le2$ take $t=U/W$ on that ray and set
\begin{equation}\label{eq:matched}
 t=\frac{cd}{r^2-ac},\quad \ell_c=\sqrt{1-t^2},\quad
 J_c=\frac{1-ac/r^2}{1-ac/4},\quad \mathcal{C}_c=J_c(W+\ell_c H-tU).
\end{equation}
Since $h^2-ap^{3/2}>0$, the denominator stays positive. The radial derivative $t'=t(A-Bt)$ gives $0<t\le t_2$ inward. By Sec.~\hyperlink{sec:s1}{S1}, $z\le\sqrt{1-y^2}$, so $\mathcal{C}_c\ge0$. We also need $z\ge-1$, which follows from Eq.~(\ref{eq:shell}) and $r^2(1-\sin\theta)+a^2\cos^2\theta\ge ad\cos^2\theta$.

\clearpage
\noindent Linearity ensures conservation of the sum of $\mathcal{C}_c$ at each collision. The factor $J_c$ in Eq.~(\ref{eq:matched}) is normalized at $r=2$ and chosen to cancel the terms in $Bt^2yz$ in the derivative. Substituting $J_c'/J_c=Bt$ into the radial equations gives
\begin{equation}\label{eq:mtransport}
 \begin{aligned}
 \frac{\dot{\mathcal{C}_c}}{J_c dW^2}&=D_c-\ell_c rm^2/W^2,\\
 D_c&=(Bz-A)(y+\ell_c)-\frac{t^2(A-Bt)}{\ell_c}y^2-t(A-Bt)yz+Bt y(1+\ell_c y-tz).
 \end{aligned}
\end{equation}
At fixed $y$, $D_c$ is affine in $z$ with slope $B\ell_c+(B-At)y$. For a nonnegative slope its maximum occurs at $z=\sqrt{1-y^2}$, where
\[
 \ell_cD_c=(1+\ell_c y-tz)[-A+Bt+(B-At)z]\le0 .
\]
The sign follows from $A\ge B$ and $(A-Bt)^2-(B-At)^2=(A^2-B^2)(1-t^2)\ge0$. If $B\ge At$, the slope is at least $At-B(1-\ell_c)\ge0$. A negative slope therefore requires $At>B$ and $y>0$. At the other endpoint,
\[
 D_c(y,-1)=-\ell_c(A+B)-(1-t)(A+B)y+\frac{t}{\ell_c}(B-At)y^2\le0 .
\]
Thus $\dot{\mathcal{C}_c}\le0$ throughout the inner region. At $a=a_c$ the estimates extend to $r=2$ by continuity.

On a free excursion beyond $r=2$, the particle returns with the same $W,U$ and opposite $H$ by radial separation. Hence $\mathcal{C}_c$ changes by $-2\ell_c(2)|H_2|\le0$, where $H_2$ is the outward value of $H$ at $r=2$. This holds even if the latitude changes. Thus an exterior excursion cannot increase the value carried to the next collision. Sum over all vertices as in Eq.~(\ref{eq:sum}), retaining only the escaping products on the output side by nonnegativity. At $r=2$ each incident particle contributes at most $e\,\mathcal{C}_c(I_p)$ and each escaping particle at least $e\,\mathcal{C}_c(O_p)$. Hence
\[
 E_{\rm esc}\,\mathcal{C}_c(O_p)\le E_{\rm in}\,\mathcal{C}_c(I_p).
\]
A collision outside $r=2$ would invalidate the return argument. The global comparison quantity in the Letter avoids this restriction because it equals $e$ everywhere outside the sphere.

To approach the bound, recall that at $r=2$, $H$ specifies a unit-energy equatorial photon. With $D_0=4/a$, energy and nullity give $W+U=D_0$ and $W-U=H^2/D_0$. At $r=2$, $J_c=1$. Completing the square on this unit-energy curve gives
\[
 \mathcal{C}_c=\frac{1+t_2}{2D_0}(H-H_Y)^2,\qquad H_Y=-\frac{D_0\ell_c(2)}{1+t_2}.
\]
It vanishes on the future ray $Y\propto(1,-\ell_c(2),t_2)$. Equal values at the incident endpoints place $H_Y$ at their midpoint. Thus
\begin{equation}\label{eq:midpoint}
 \begin{aligned}
 H_p&=-2w_p/a,\qquad H_q=-2w_q/a,\qquad H_o=-H_p,\\
 H_Y&=(H_p+H_q)/2,\qquad
 \frac{\mathcal{C}_c(I_p)}{\mathcal{C}_c(O_p)}=\frac{(H_p-H_Y)^2}{(H_o-H_Y)^2}.
 \end{aligned}
\end{equation}
Substitution yields Eq.~(\ref{eq:restricted}). For $p>2$ denote this limiting ratio by $\eta$. For a collision with inputs along $I_p,I_q$ and products along $O_p,Y$, assign to $I_p$ and $O_p$ the respective fractions of the total incident energy
\begin{equation}\label{eq:fractions}
 f_p=\tfrac12(1+\sqrt{\eta}),\qquad f_{\rm esc}=\eta .
\end{equation}
The retrograde input carries the remaining fraction $1-f_p$ and the inward recoil carries $1-\eta$. Put $u=H_p-H_Y=-(H_q-H_Y)$ and $v=H_o-H_Y$. Since $\sqrt\eta=u/v$, the first two energy-weighted moments of $H-H_Y$ agree,
\[
 (2f_p-1)u=\eta v,\qquad u^2=\eta v^2 .
\]
Together with equality of total energy, these identities conserve $W,H,U$ exactly. The recoil is inward with $a<b=a+c<a+p^{3/2}$.

Perturb both incident impact parameters into the capture interval. Recalculate $H_p,H_q$ at $r=2$ using $H=-\sqrt{P_2^2-a^2(b-a)^2}/a$ and set $H_o=-H_p$. Insert these values into the second line of Eq.~(\ref{eq:midpoint}) for the midpoint and ratio of squared differences, then use Eq.~(\ref{eq:fractions}) for the fractions. All four orbits acquire strict radial margins, even at $p=2$ where the limiting recoil vanishes.

Now move the collision to $r<2$, fixing the three impact parameters and incident fractions. Normalize the total incident momentum $T$ and escaping momentum $O$ to unit Killing energy. Null recoil requires $\eta=g(T,T)/[2g(T,O)]$ for the Kerr metric $g$. Since $T$ is timelike, this ratio varies continuously. The strict margins preserve all four connections for small displacements. Taking $r\to2$ first, then approaching the critical directions, proves Eq.~(\ref{eq:restricted}) as a supremum.

\clearpage
\hypertarget{sec:radius}{}%
\noindent The comparison at $r=2$ used $2\le p$ to control both the incident directions and transport. For any $0<a<1$ the same argument works at a sphere of radius $h<R\le p$, provided \emph{every reaction} occurs at $r\le R$. Initial and escaping orbits connect to infinity, and intermediate particles may leave the sphere and return freely. Only participating particles count. With the same radial restriction on the two suprema, we obtain
\[
 \eta_R\equiv\sup_{\rm finite\ networks}\eta
 =\sup_{\text{one equatorial }\gamma\gamma\to\gamma\gamma\text{ at }R}\eta,\qquad \eta_R\begin{cases}<1 & (R<p),\\=1 & (R=p).\end{cases}
\]
For $a>a_c$, $p<2$. A network extracting energy must then contain at least one reaction at $r>p$. A free excursion there is insufficient. This necessary condition imposes no efficiency bound on the collision in Sec.~\hyperlink{sec:s3}{S3}, which takes place at $r_0>p$.

Use the unit-energy normalization and $s=s(b)$ of Eq.~(\ref{eq:spherical}). Set $d_R=d(R)$. Since $R\le p\le s$, the bound $\mathcal K+m^2R^2\le K_c$ still holds. In Eq.~(\ref{eq:directions}) replace $D/a$ by $D_R/d_R$, where
\[
 B_{s,R}=(s+R)^2-\frac{4s\Delta_s}{(s-1)^2}>0,\qquad
 D_R=\sqrt{P_R^2-\Delta_R K_c}=(s-R)\sqrt{B_{s,R}} .
\]
Differentiating in $b$ gives, with endpoint values taken by continuity,
\[
 D_R'=-\frac{a[(s+1)R+s(s-3)]}{(s-1)\sqrt{B_{s,R}}}<0,\qquad
 D_R''=-\frac{a^2(R+3s)\Delta_R}{N_s B_{s,R}^{3/2}}<0 .
\]
The first bracket is positive already at $R=1$. For the trial form below, $W$ and $U$ are affine in $b$, while $D_R$ is decreasing and concave. Thus the same endpoint argument applies. At $s=p,q$, set $U_s=b(s)-a$, $W_s=(R^2-aU_s)/d_R$ and $H_s=-\Phi(s,R)/d_R$. Write $I_s=(W_s,H_s,U_s)$ and $O_p=(W_p,-H_p,U_p)$.

Put $\mathcal L_t=W+\sqrt{1-t^2}\,H-tU$ for $0\le t\le1$. At $t=0$, $d_R[\mathcal L_0(I_p)-\mathcal L_0(I_q)]=\Phi(q,R)-\Phi(p,R)-a(U_p-U_q)>0$ by the mixed derivative of $\Phi$ given above. The difference decreases strictly in $t$ and is negative at $U_p/W_p\le1$. Let $t_R$ be its unique zero. In Eq.~(\ref{eq:matched}) use $c=t_R R^2/(d_R+at_R)<p^{3/2}$ and normalize $J_c$ with denominator $1-ac/R^2$. The transport proof applies because $A\ge B$ up to $p$. Indeed $r\Delta(A-B)$ vanishes at $p$ and has derivative $3-2r-2a(r-1)/d<0$. For $a\le1/2$ use $r>h>3/2$. For $a>1/2$ use $r>1$ and $(r-1)/d>1$. Also $z\ge-1$ follows for any exterior radius from $r^2/2+a^2\ge ad$ and Eq.~(\ref{eq:shell}). Free excursions reverse $H$ as before. Therefore
\[
 \eta_R\le \frac{\mathcal L_{t_R}(I_p)}{\mathcal L_{t_R}(O_p)}
 =\frac{W_p+\sqrt{1-t_R^2}\,H_p-t_R U_p}{W_p-\sqrt{1-t_R^2}\,H_p-t_R U_p}\le1 .
\]
The last inequality is strict for $R<p$ since $H_p<0$ there.

For $R<p$ the inward null direction $Y=(1,-\sqrt{1-t_R^2},t_R)$ lies strictly between $I_q$ and $I_p$ on the inward arc of the equatorial sky. The outward direction $O_p$ lies on the other arc. The linear form $\mathcal L_{t_R}$ is the negative Lorentz inner product with $Y$ in these scaled components. In the rest frame of $I_p+I_q$, equal values of the form on the two inputs put $Y$ perpendicular to the incident spatial axis. Choose coordinates so that
\[
 I_p=(D_*,D_*,0),\qquad I_q=(D_*,-D_*,0),\qquad
 Y\propto(1,0,-1),\qquad O_p=(o_0,o_1,o_2).
\]
Here $D_*$ is the common scaled input energy in this frame and $o_0,o_1,o_2$ are the components of $O_p$. The boost maps the two arcs continuously to opposite semicircles, so $o_2>0$. The ratio of the forms is $\eta_*=D_* /(o_0+o_2)$. Take the incident energy fraction $f$ along $I_p$ with $2f-1=o_1/(o_0+o_2)$. Then $0<f<1$ and
\[
 f I_p+(1-f)I_q-\eta_* O_p=\eta_*o_2(1,0,-1).
\]
The recoil is future null and inward in the original frame, with $a<b=a+c<a+p^{3/2}$. Move both incident impact parameters slightly inside the capture interval, reverse the prograde input radially to obtain the escaping ray and recompute the matching root and fractions. The strict inequalities persist by continuity, and the three connecting orbits now reach infinity in the required time directions. This proves sharpness for $R<p$. At $R=p$, use the same perturbation at fixed $R$. The perturbed prograde input has $H<0$ and the matching root tends to $t_p<1$. The ratio tends to one as $H\to0$, while the recoil stays inward with vanishing energy. No limiting double-root orbit has to arrive from infinity.

\clearpage

\hypertarget{sec:s5}{}%
\pdfbookmark[1]{Exterior preparation and free return in two-collision processes}{part5}
{\noindent\large\bfseries S5\quad Exterior preparation and free return in two-collision processes\par}\smallskip

The two examples distinguish a collision outside the ergoregion from free motion through the same region. In the first, an exterior collision prepares one of the particles that later produces a negative-energy photon. In the second, an intermediate photon leaves the ergoregion and returns without interacting. Both events in the second example lie inside the ergoregion. Its spin exceeds $a_c$, so Eq.~(\ref{eq:restricted}) does not apply. The \hyperlink{sec:radius}{radial bound in S4} does apply since $R=1.5<p\simeq1.5579$.

Capital letters label particles and also denote their momenta in sums. In particular, $M$ labels the intermediate photon, while radii are in black hole mass units. For an equatorial photon with signed energy $e$ and angular momentum $L$, the scaled Carter components are $U=L-ae$, $W=(r^2e-aU)/d$ and $H=\pm\sqrt{W^2-U^2}$. Positive $H$ denotes outward motion. For $e\ne0$, set $b=L/e$. The radial potential reduces to
\[
 f_b(r)=\mathcal{R}(r)/(e^2r)=r^3+(a^2-b^2)r+2(b-a)^2 .
\]
In both examples a single photon travels between the two events and fixes their separation in time and azimuth. Time translation and axial symmetry allow the third incident particle to arrive at the second event.

For the exterior preparation collision, take $a=0.5$. At $r=8$ choose total components $(w,0,u)$ with $u=2.5$, $w=(64-au)/d(8)$ and split this momentum into two incident photons in $(W,H,U)$ order,
\begin{equation}\label{eq:first}
 A,B=\tfrac12\left(w\pm24u/25,\ \pm7\sqrt{w^2-u^2}/25,\ u\pm24w/25\right).
\end{equation}
For both photons, $e>0$ and $f_b(5)<0<f_b(8)$. Strict convexity places their outer turning points between $5$ and $8$. At the collision $A$ (upper sign) has already turned and $B$ is still falling. They produce two photons $M,D$ with $(e,L)=(0.5,1.5)$ each and opposite radial components. Their total momentum is $(w,0,u)$, exactly that of $A,B$. Photon $D$ escapes and $M$ travels inward.

At $r=1.95$, photon $M$ collides with an inward photon $C$ carrying $(e,L)=(0.5,-2)$. For $b=3,-4$, the minimum of $f_b$ on the positive axis is positive, confirming the connections of $M,D,C$. Emit an inward photon $N$ with $(e,L)=(-0.001,-0.05)$. Conservation fixes the other product to $X=M+C-N$, with $(e,L)=(1.001,-0.45)$ and $m^2\simeq2.85097837$. Both products have $W>0>H$. For each, let $R$ denote the production radius and set $P_*=\min(h^2e-aU,R^2e-aU)$. Then
\begin{equation}\label{eq:capture}
 P_*>0,\qquad \mathcal{R}(x)\ge P_*^2-\Delta_R(U^2+m^2R^2)>0\qquad (h\le x\le R).
\end{equation}
The lower bounds exceed $6.51\times10^{-5}$ for $N$ and $13.89$ for $X$. Both enter the hole. The positive energy of $X$ more than compensates for the negative energy of $N$, giving $E_H=1$, $L_H=-0.5$ and $E_-=0.001$. The left side of Eq.~(13) is $1.066987$, while the right side is $0.304218$ with $C_0$ and $0.396597$ with $C_\Gamma$. The second collision alone receives $e_M+e_C=1$. The first collision also sends $D$ back to infinity. Counting $A,B,C$ once each gives $E_{\rm in}=1.5$. Only $D$ escapes, so $E_{\rm esc}=0.5$ and $\eta=1/3$.

\medskip
\noindent\begin{minipage}[t]{.485\linewidth}
\vspace{0pt}
For $a=0.9$, both collisions occur at $R=1.5$ (Fig.~\ref{fig:return}).
\begin{center}
\begin{tabular}{lrrr}
\toprule
Leg & $e$ & $b$ & $\operatorname{sgn} H$\\
\midrule
$A$ & $0.50$ & $2.8$ & $-$\\
$B$ & $0.10$ & $-6.0$ & $-$\\
$M_{\rm out}$ & $0.005$ & $-7.0$ & $+$\\
$M_{\rm back}$ & $0.005$ & $-7.0$ & $-$\\
$C$ & $0.40$ & $2.7$ & $-$\\
$D$ & $0.01$ & $2.8$ & $+$\\
\bottomrule
\end{tabular}
\end{center}
The two entries for $M$ describe one photon. Its first radial zero beyond $R$ is a simple turn at $3.42090807$. The round trip takes $39.716879$ in Boyer--Lindquist time. For $A,B,C,D$ the minimum of $f_b$ is positive. The inward recoils $X=A+B-M_{\rm out}$ and $Y=M_{\rm back}+C-D$ have $m^2\simeq0.846972$ and $0.056324$, respectively. Both satisfy Eq.~(\ref{eq:capture}). Only $D$ escapes, giving $\eta=0.01$.
\end{minipage}\hfill
\begin{minipage}[t]{.49\linewidth}
\vspace{0pt}
\includegraphics[width=\linewidth]{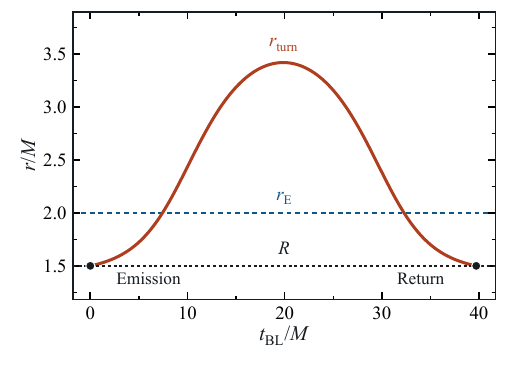}
\captionof{figure}{Radial motion of the intermediate photon between two collisions at $R=1.5$ in black hole mass units. The photon crosses the equatorial stationary limit (dashed line) twice. It turns freely outside the ergoregion and returns to the second collision.}\label{fig:return}
\end{minipage}

At $a=0.9$ the supremum for $r\le1.5$ is $\eta_R\simeq0.51337$. One collision at $r_0=1.8$ yields $\eta\simeq1.00459$ (Sec.~\hyperlink{sec:s6}{S6}). Crossing $p$ freely and colliding beyond $p$ have different consequences.

\clearpage

\hypertarget{sec:s6}{}%
\pdfbookmark[1]{Stationary fluxes and scattering parameters}{part6}
{\noindent\large\bfseries S6\quad Stationary fluxes and scattering parameters\par}\smallskip

For $0<a\le a_c$, the geodesic inequality also bounds the net outward flux of stationary kinetic matter. Let $T^{\mu\nu}$ be symmetric, stationary, continuously differentiable throughout the exterior, bounded in regular frames up to the future horizon, and conserved, $\nabla_\mu T^{\mu\nu}=0$. Assume no internal boundaries or external force densities. At each point require a representation
\begin{equation}\label{eq:kinetic}
 T^{\mu\nu}(x)=\int p^\mu p^\nu f(x,p)\,\mathrm d\mu_x(p),\qquad f\ge0,
\end{equation}
where $f$ is the particle distribution and $\mathrm d\mu_x$ a nonnegative measure on future mass shells at $x$. Assume finite second moments. Mixtures of masses are allowed. For the current $J_X^\mu=-T^{\mu\nu}X_\nu$, conservation and Eq.~(7) give, away from $r=2$,
\begin{equation}\label{eq:current}
 \nabla_\mu J_X^\mu=-T^{\mu\nu}\nabla_{(\mu}X_{\nu)}
 =\int\frac{1}{\Sigma}\frac{\mathrm d\mathcal F}{\mathrm d\lambda}\,f\,\mathrm d\mu_x\le0.
\end{equation}
The derivative is evaluated on the geodesic through $(x,p)$. No derivative of $f$ appears, so collisions are allowed. The inequality holds weakly across $r=2$. The one-sided singularity is $O(|r-2|^{-1/2})$ and continuity of $X$ cancels the two interface fluxes. At the simple horizon, Eq.~(\ref{eq:ingoing}) gives $X=O(d)$ and $\nabla X=O(1/d)$ in ingoing coordinates. The latter is locally integrable.

At $R>2$, $X=\partial_t=\partial_v$, so the radial energy current is $J_X^r=-T^r{}_t$. Integrate over $h+\epsilon\le r\le R$ with $\epsilon>0$ between two translates of $v-r=\mathrm{const}$. Each slice has normal covector of squared norm $-1-2r/\Sigma$. The time faces cancel by stationarity and regularity excludes an axis flux. With radial measure $\Sigma\sin\theta\,\mathrm dv\,\mathrm d\theta\,\mathrm d\tilde\phi$, the inner flux is $O(d(h+\epsilon))$. Taking $\epsilon\downarrow0$ leaves, per unit Killing time,
\begin{equation}\label{eq:flux}
 \int_{r=R}-T^r{}_t\,\Sigma\sin\theta\,\mathrm d\theta\,\mathrm d\tilde\phi\le0.
\end{equation}
Equation~(\ref{eq:flux}) bounds the net flux including infall. Sources, internal boundaries and energy storage require separate terms. The dominant energy condition alone does not imply Eq.~(\ref{eq:kinetic}). Equation~(13) concerns particle networks.

For Fig.~3, we used OpenAI Codex (GPT-6) to help implement the orbit and interval calculations. For $t=\tan(\psi/2)$ and $e_{\rm in}=1/2$ per particle, we give $\eta(0.10)$ and a lower bound over each interval.
\begin{center}
\begin{tabular}{cccccccc}
\toprule
$a$ & $x_0$ & $r_0$ & $\mu$ & $e_{\rm in}/\mu$ & $t$ & $\eta(0.10)$ & $\eta$ \\
\midrule
$0.99$ & $1.20$ & $1.50$ & $0.25$ & $2$ & $[0.05,0.15]$ & $1.012993$ & $>1.00032$ \\
$0.9999$ & $1.02$ & $1.20$ & $0.50$ & $1$ & $[0.05,0.25]$ & $1.079586$ & $>1.02173$ \\
\bottomrule
\end{tabular}
\end{center}
Outward-rounded interval arithmetic (\texttt{mpmath.iv}, 55 decimal digits) on 300 rational subintervals of width $0.001$ gives $H_+>0$, $e_-<0$ and $(\mathcal R_+/x)'(r_0)>0$ using $\sin\psi=2t/(1+t^2)$ and $\cos\psi=(1-t^2)/(1+t^2)$. The incident polynomial (\ref{eq:cubic}) is negative at $x_0$ and positive at $r_0$. At $e_{\rm in}=\mu$ it reduces to a strictly convex quadratic, so the outer turn persists. Openness in Sec.~\hyperlink{sec:s3}{S3} requires $e_{\rm in}>\mu$. For Fig.~3(a), we integrated the radial geodesic equations with the collision at time zero.

In the three examples below, both products start at radial turns ($H_+=H_-=0$) when $t=0$. For $0<t\le t_{\rm listed}$, $H_+>0>H_-$. The energy and radial-potential tests include $t=0$.
\begin{center}
\begin{tabular}{ccccccc}
\toprule
$a$ & $x_0$ & $r_0$ & $\mu$ & $t$ & $e_{\rm in}/\mu$ & $\eta-1$ \\
\midrule
$0.71$ & $1.996$ & $1.998$ & $4\times10^{-7}$ & $4\times10^{-5}$ & $1.25\times10^6$ & $1.04707\times10^{-8}$ \\
$0.80$ & $1.900$ & $1.950$ & $0.002$ & $0.010$ & $250$ & $1.80573\times10^{-4}$ \\
$0.90$ & $1.700$ & $1.800$ & $0.010$ & $0.020$ & $50$ & $4.58506\times10^{-3}$ \\
\bottomrule
\end{tabular}
\end{center}

To test inclined collisions, take the equatorial totals $W_0,U_0$ from the last row. At $\theta=\pi/2+i$, fix the scaled Carter components $(W,H,p_\theta,V)_{\rm tot}=(W_0,0,0,U_0)$. Away from the equator this fixes $V_{\rm tot}$, while $U_{\rm tot}$ varies. With $\Sigma$ and $d$ evaluated at the event, use $\chi=\sqrt{1-4\mu^2\Sigma/(W_0^2-U_0^2)}$. In the center-of-momentum frame the initial and final unit directions in radial, polar and azimuthal order are
\[
 \pm(\sqrt{1-s^2-j^2},j,s),\qquad
 \pm(\sin(\psi+\Delta\psi)\cos j,\sin j,\cos(\psi+\Delta\psi)\cos j).
\]
Here $i$ shifts the polar angle, $s,j$ are incident azimuthal and polar direction cosines, and $\Delta\psi$ shifts the outgoing angle. We also use $j$ as the outgoing elevation in radians. For each of $i,s,j,\Delta\psi$, take zero and both signs of $0.010,0.015,0.005,0.008$, respectively, with angles in radians. After boosting, recover $U$ from Eq.~(\ref{eq:shell}) and recompute $\mathcal K$ for each particle. Normalize by the actual incident energy $E_{\rm in}=(dW_0+a\sin\theta\,U_0)/\Sigma$. All 81 cases admit extraction, with $\min(\eta-1)\simeq0.0044001440$. Section~\hyperlink{sec:s3}{S3} supplies the analytic openness argument.

\end{document}